# Nanoconfinement and Surface Chemistry Shape the Hydrogen-Bond Network of Water in Nanoporous Titania

Gloria Davidova[1], Priscila Vensaus[1], Diana Dall’Aglio[1], Hatice Altug[2], Giulia Tagliabue*[1]

[1]Laboratory of Nanoscience for Energy Technologies, STI, École Polytechnique Fédérale de Lausanne, 1015 Lausanne, Switzerland

[2]Institute of Bioengineering, École Polytechnique Fédérale de Lausanne, 1015 Lausanne, Switzerland

*Correspondence to giulia.tagliabue@epfl.ch

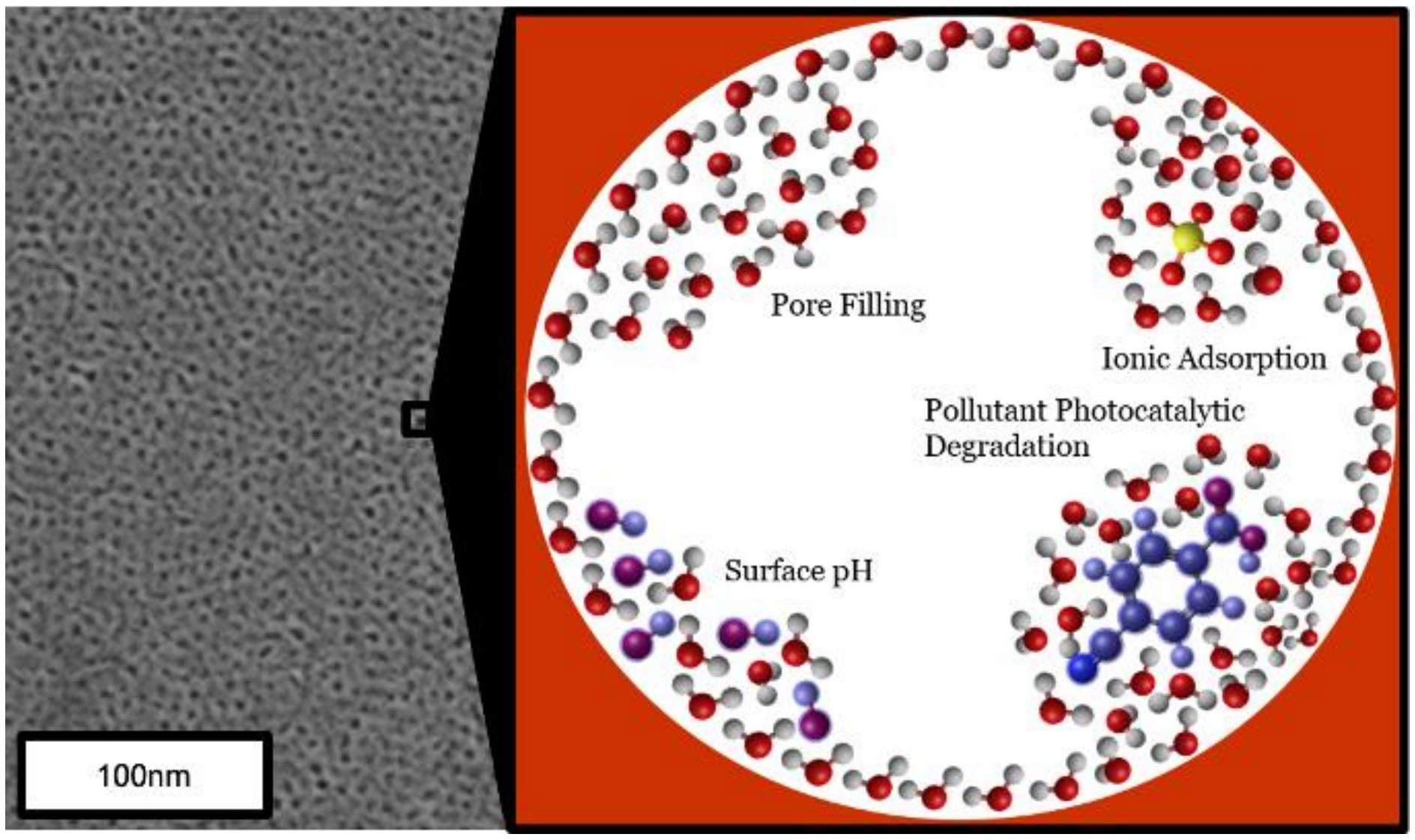

## Abstract

Water fills or lines the pores of nanoporous semiconductors in almost every application, from photocatalytic purification to solar fuels and energy storage. Its local structure determines its function in nanoporous systems by affecting interfacial photochemistry, molecular and charge mobility, and surface adsorption. Here we characterize the hydrogen-bond network of water confined in mesoporous $TiO_2$ films with 3 and 7 nm pores *in operando* by transmission FTIR spectroscopy, to understand how water structure evolves. Decomposing the OH stretching band into low-density (tetrahedral) and high-density (disordered) populations yields a structural ordering parameter, $\chi$, which we first calibrate against pore filling: $\chi$ rises nonlinearly as the pores dry, revealing a strongly hydrogen-bonded surface layer that persists while disordered pore water leaves first. During UV-driven photocatalytic degradation of adsorbed cyanobenzoic acid, used here as a model light-driven surface reaction, we simultaneously track the pollutant quantity and adsorbed water structure and find that surface water re-adsorbs and becomes progressively ordered as the reaction proceeds at a rate that depends on pore size. The hydrogen-bonding network of water responds to surface charge, revealed by a minimum of $\chi$ near the point of zero charge, and to the identity of different adsorbed ions. Understanding the evolving structure of water in nanoporous titania is crucial to optimizing the operating conditions in all technologies in which it is used. These results establish $\chi$ as an *operando* descriptor of confined interfacial water structure in nanoporous semiconductors and identify how pore size, hydration, pH and ionic environment shape it.

## Introduction

Nanoporous materials play a key role in diverse applications, from energy generation to sensing and drug delivery, owing to their high specific surface area (SA) that provides maximal interaction with surrounding liquids or gasses and enables enhanced performance compared to planar bulk surfaces. Nanoporous titania (np-$TiO_2$) has become an especially important material[1] as its semiconducting properties coupled with its high SA, short molecular diffusion lengths, and low density make it advantageous for optimal operation in a broad range of applications including photocatalytic chemistry for air and water purification or sustainable fuel production,[2–8] energy storage[9–11] and supercapacitors,[12,13] photovoltaic energy generation,[14,15] biomedical sensing or scaffolding,[16–19] molecular sieving,[20] and extreme thermal or acoustic insulators.[21–23]

In most of these applications, water is used as a solvent or reactant and persists in the pores in typical environmental humidities. Extensive studies of solid-liquid interfaces have shown that the degree of surface-induced ordering in molecular water networks determines not only the mobility and adsorption of surface species, but also charge mobility through nanochannels and interfacial charge transport[24,25], as well as reactivity.[26,27] Therefore, the surface water (SW) layer at the interface of a material affects mechanisms and kinetics of chemical processes.[28] In particular, the structure of surface adsorbed water can affect reactant surface binding ability,[29] proton transport,[30] and reactant diffusion.[31] For example, Yang *et al.* have demonstrated boosted selectivity of protein enrichment due to interfacial water organization on titania covered microspheres.[32] In nanoporous semiconductors, the same interfacial effects are expected to occur but with their impact on the surface chemistry proportionally magnified by the large amount of available interface. The presence of nanoconfinement adds the need for further accounting of intermolecular interactions in such systems. Thus, molecular-level understanding of nanoconfined water structure and responsivity is crucial to engineering the optimal structure of nanoporous materials and steering photocatalytic, energy storage, photovoltaic, and biomedical applications toward desired outcomes and processes. Yet, despite the persistent presence of nanoconfined water and its involvement in molecular and charge transport, it has seldom been characterized in np-$TiO_2$. Moreover, the interdependence of the water structure and np-$TiO_2$ functionality has been largely overlooked.[25,33,34]

Infrared spectroscopy has seldom been used to describe the structure of nanoconfined water in np-$TiO_2$ or how it depends on environmental processes and conditions. Nonetheless, Raman spectroscopy studies have laid the groundwork to understand the water network structure in np-$TiO_2$ by characterizing vibrational features of nanoconfined water in np-$TiO_2$ .[35] Also, previous works have provided insight to the structure of water in nanoporous silica[36–39] with Raman spectroscopy as a function of pore filling and hydration to find that greater nanopore hydration increases water density within the pores and that nanoconfined water in mesoporous silica exhibits decreased freezing and melting points, surface tension, and density due to its perturbed hydrogen-bonding network under confinement.[40] Moreover, surface-enhanced Raman spectroscopy has enabled the systematic study of water in confined spaces.[41] FTIR spectroscopy, a complementary technique to probe the vibrational motion of molecular bonds, has similarly been used to characterize the structure of nanoconfined water in porous silica, planar aqueous $TiO_2$ interfaces, and anatase $TiO_2$.[42–45] These works have brought attention to the relationship between nanoconfinement and water network structure. FTIR studies of water within np-$TiO_2$ have invoked its semiconducting properties by indicating photoinduced hydrophilicity is achieved on the interface by a photoinduced charge transfer and a thermal process[46] and recorded the photocatalytic formation of hydroperoxide under molecular oxygen[47] without investigating intermolecular water molecule interactions. Moreover, Li *et al.* have detected the progress of a photocatalytic degradation reaction in np-$TiO_2$ with spectroscopic ellipsometry and evaluated the role of atmospheric $H_2O$ and $O_2$ on reactivity,[48] but without vibrational spectroscopy the simultaneous detection of the evolving structural network of water within semiconducting nanopores was not possible. Finally, molecular dynamics simulations of nanoconfined water interactions at titania interfaces[49–51] and temperature dependence of water structure and mobility under nanoconfinement[52] have been carried out, but there remains a need for experimental evidence of these predictions.[53] Therefore, the in-situ characterization of nanoconfined water responsivity in porous semiconductors, and np-$TiO_2$ specifically, where doping and illumination conditions affect surface charging and hence water structural ordering, and how those water networks evolve with photocatalytic progress in particular remains unstudied despite its relevance in the performance of applications using np-$TiO_2$.

In this work, we quantify the evolving hydrogen-bonding network of confined water within nanoporous titania thin films with 3 and 7 nm pores. By using far-field transmission FTIR spectroscopy and a modal decomposition of the OH stretching band, we define a single structural ordering parameter, $\chi$, to track the evolving water network structure. We first calibrate $\chi$ against pore filling during evaporation, then monitor it *in operando* during a photocatalytic degradation reaction and finally test its response to surface charge and adsorbed ions, thus providing key mechanistic insight to the molecular restructuring of water in different scenarios.

First, our experimental results about the water structure with pore diameter and degree of hydration - specifically that a strongly bound and immobilized SW layer is closest to the interface and is followed by decreasingly ordered bulk-like water as distance from the interface increases - are in agreement with previous molecular dynamics predictions and NMR data.[50,51] Second, we go beyond the work of Li *et al.* and Belhadj *et al.* by monitoring - simultaneously and in the same spectra - the photocatalytic degradation of surface-adsorbed cyanobenzoic acid and the restructuring of the surrounding water, which becomes progressively more ordered as the reaction proceeds. We additionally characterize the response of the water network to surface charge and surface-adsorbed ionic species, which has yet to be studied in nanoporous titania. Finally, we show that $\chi$ reaches a minimum near the point of zero charge (PZC), providing a label-free estimate of the PZC inside a mesoporous film, where conventional measurements are difficult. All together, these results lay groundwork for understanding the response of water networks in dynamical environments. This understanding is essential to engineer optimal operational environments in photocatalytic, energy storage, photovoltaic, and biomedical applications.

# Results and Discussion

## 1. Nanoporous Titania Thin Films: Fabrication and Characterization

Porous titania is a chemically stable, nonvolatile, nontoxic, hard, inexpensive, lightweight, biocompatible, high surface material, often used for photo-electrochemistry because of its semiconducting properties.[54] Pore size is a key tunable property of this material that is expected to influence the fraction of water in the pores,[42] the degree of water network structural ordering,[55] and ultimately ion and molecular mobility in the material.[56] Similarly, environmental humidity determines the degree of pore filling which in turn dictates the types of water clusters present in the titania nanopores.[51,57]

We prepared porous $TiO_2$ films with distinct pore sizes by evaporation-induced self-assembly (EISA) following the process illustrated in **Figure 1a**.[58] A solution containing the Ti precursor and structure-directing surfactant molecules was spin-coated onto $CaF_2$ substrates, followed by annealing to transform the surfactant micelles into spherical voids (see **Methods** section for further details). Brij58 and Pluronics® F127 were used as templates to produce porous titania thin films with either $(3.2 \pm 0.3)$ or $(7.2 \pm 0.3)$ nm pore sizes, respectively, as estimated from SEM images (**Figure S1**). **Figure 1b** shows a top-down SEM view of the 7 nm pore film, and **Figure 1c** gives the cross-sectional SEM images of the porous $TiO_2$ films with 3 (top) and 7 nm (bottom) pore sizes. BET analysis of the 7 nm pore film gives a specific surface area of 140 $m^2/g$ (**Figure S2**). For the 3 nm pore film, we estimate a surface area about 20% higher ($\approx 168$ $m^2/g$) from the ratio of the residual surface-water content of the two films after evaporation. Spectroscopic ellipsometry gives porosities of 28.3% and 32.5% for the 3 and 7 nm pore films, respectively (**Figure S3**). The semiconducting properties of the porous titania are demonstrated by the absorptance (A) spectrum shown in **Figure 1d** calculated from the reflectance (R) and transmittance (T) measured with an integrating sphere as $A = 1-T-R$ (R and T shown in **Figure S4**). We estimate a bandgap of approximately 3.1 eV or 400 nm (**Figure S5**).

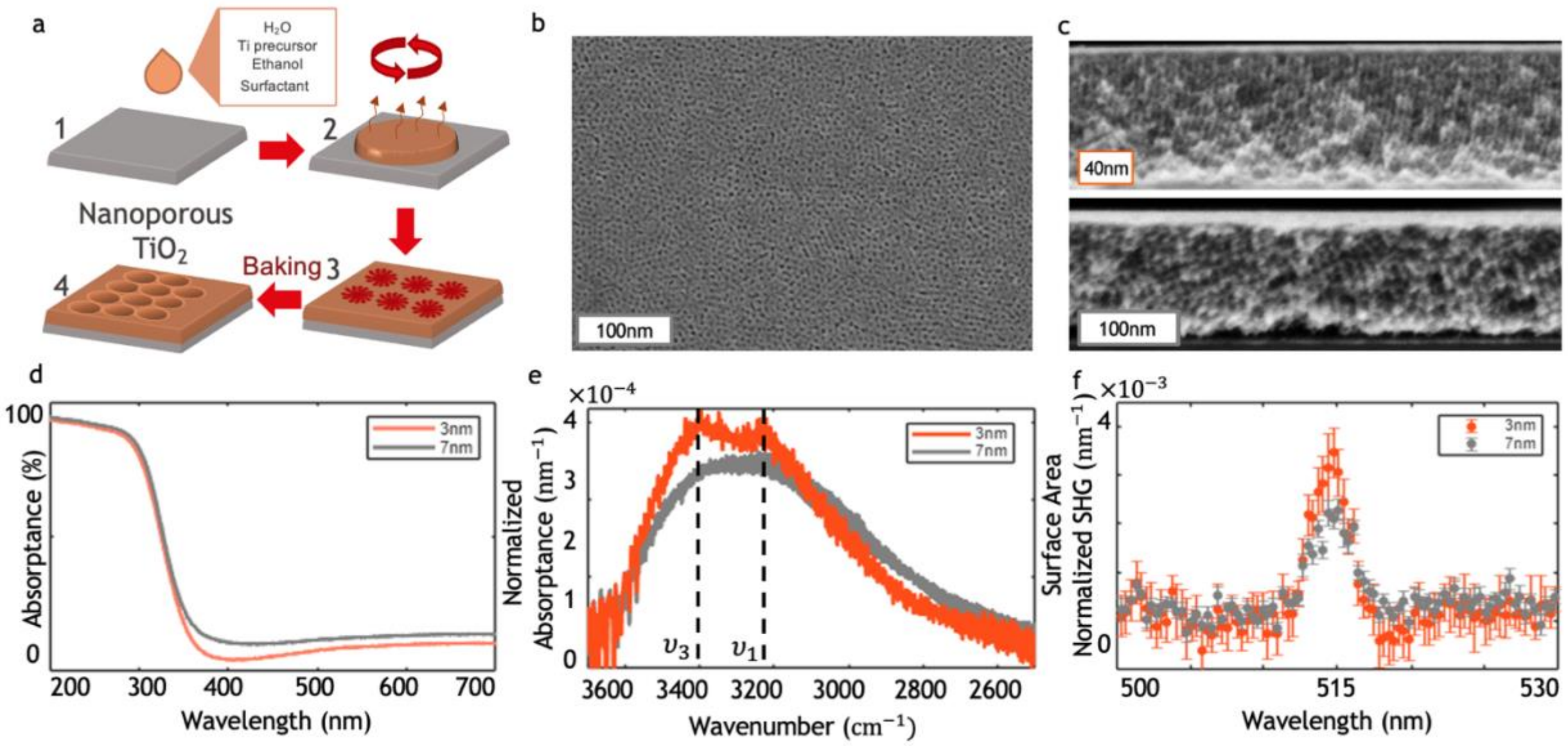

**Figure 1. Nanoporous titania.** (**a**) Procedure to fabricate nanoporous titania films: (1) A sol containing water, titanium isopropoxide, acetylacetone, ethanol, and a surfactant template are dropped and (2) spin-coated onto the surface of calcium fluoride. (3) Evaporation induced self-assembly (EISA) leads to an ordered structure of the template. (4) The sample is then annealed so that the surfactants become voids (pores). (**b**) Top-down SEM of 7 nm pore size film and (**c**) cross-sectional SEM of the films with 3 nm (*top*) and 7 nm (*bottom*) pore sizes. (**d**) UV-vis absorption spectra. (**e**) Far-field FTIR measurement of plasma-treated films with pore sizes of 3 and 7 nm, expressed as $1 - T$ and normalized by film thickness, at the O–H stretching vibrational region of the surface adsorbed water. Dashed lines indicate the asymmetric ($\nu_3$) and symmetric ($\nu_1$) OH stretching vibrations. (**f**) SHG measurement of films with normalization to their respective thickness and relative available surface area.

FTIR spectroscopy is well suited to probe water in nanoporous systems as it can directly probe molecular vibrations in the mid-infrared spectral region. The spectra of OH stretching vibrational modes of liquid water are composed of the asymmetric, $\nu_3$ (3400 $cm^{-1}$), and symmetric, $\nu_1$ (3220 $cm^{-1}$), stretching modes. These are particularly sensitive to the intermolecular interactions of water, and are well suited to interrogate hydrogen-bonding in water networks and to describe interfacial interactions.[59–61] After the nanoporous $TiO_2$ films are plasma treated, a thin layer of surface water (SW) coating the pore channels persists at standard room humidity conditions (30% RH) and can be detected by far-field FTIR spectroscopy (see **Methods**). **Figure 1e** shows the absorption of the $\nu_1$ (right peak) and $\nu_3$ (left peak) OH stretch vibrations of only SW molecules adsorbed on films of different thicknesses and pore sizes. The absorbance is normalized by the thickness of each film. When it is also normalized by the available surface area, the maximum absorption is the same for both pore sizes and only the lineshape differs (**Figure S6a,b**).

Firstly, we observe that the SW on the film with 3 nm pores has a higher absorption coefficient than the films with 7 nm pores as the higher surface area in films with smaller pores allows more water molecules to adsorb on the surface. Furthermore, the 3 nm pore film shows narrower $\nu_1$ and $\nu_3$ modes than the 7 nm pore films though there is no detectable shift in wavelength due to pore size. By fitting the above absorption coefficient spectra to Gaussians at $\nu_1$ and $\nu_3$, we find that $\nu_3$ has a linewidth of $\sigma = 117\ \mathrm{cm}^{-1}$ for 3 nm pores and $\sigma = 139\ \mathrm{cm}^{-1}$ for 7 nm pores. Instead for the $\nu_1$ mode, both films are similar at $\sigma = 86\ \mathrm{cm}^{-1}$ and $\sigma = 84\ \mathrm{cm}^{-1}$ for 3 nm and 7 nm respectively. We attribute the pore size-dependent difference in spread of $\nu_3$ in the films with only SW to a narrowing of the distribution of possible adsorbed water orientations due to crowding. A more comprehensive analysis of the FTIR signals will be discussed in Section 2.

Second Harmonic Generation (SHG) spectroscopy data provides complementary information to the FTIR data as the magnitude of the SHG signal is related to the amount of titania interface and oriented SW adsorbed on the pores.[62,63] By measuring the amplitude of SHG signal produced by the oriented SW along the pores of plasma-treated films with only SW, we compare nanoporous films of distinct pore sizes (**Figure 1f**). Because water is a noncentrosymmetric molecule and interfacial ordering preserves broken inversion symmetry, it has a second order nonlinear polarizability that generates SHG signal.[64] In addition, the $TiO_2$ interface also generates SHG signal. Therefore, the SHG signal depends not only on the amount of oriented SW and np-

$TiO_2$ interface but also on the orientation of the adsorbed water. The SHG signal measured for each pore size was averaged over a line scan of 10 measurements on each sample (**Figure S7**) and normalized to the film thickness and available surface area. By such normalization, we disentangle the amount of interface and SW from the orientational ordering of the SW (**Figure S7c,d**) and conclude that a larger normalized SHG signal for the 3 nm pores indicates the presence of more SW and less possible configurational arrangements of SW molecules. A large circular pore perfectly lined with water molecules has net zero dipole moment, but when confinement restricts perfect coverage of pore walls, the dipole moment becomes nonzero. Hence greater nanoconfinement of SW may yield a greater net dipole moment. This is consistent with the increased spectral structuring of the OH vibrational modes as seen in the FTIR measurements of **Figure 1e**.

## 2. Structural Evolution of Water Hydrogen-Bond Network During Evaporation

FTIR spectroscopy resolves disruptions to the spectral shape of the OH stretching vibrational modes of water and it is often coupled with modal decomposition analysis based on simulated spectra of water clusters coordinated in distinct local hydrogen-bonding environments to describe nanoconfined water in various systems.[42,65–74] The modal decomposition involves deconvolution of spectra into molecular coordination species corresponding to Gaussian peaks describing multimer, intermediary, network, and bound water populations which are further classified into low-density (LD) and high-density (HD) populations. Each oscillator in the model is composed of a set contribution of the $\nu_1$ and $\nu_3$ modes.

LD water with “ice-like” character usually best describes the first monolayers of water adsorbed on a surface of a porous material, while HD water with unstructured “liquid-like” character that has more disordered H-bonding coordination structures better describes the bulk of the water in the pores multiple monolayers away from the surface.[40,42,75] The LD water is characterized by a (I) 3140 $cm^{-1}$ band corresponding to fully hydrogen bonded water forming a strongly tetrahedral coordination network with negligible mobility and a (II) 3220 $cm^{-1}$ band corresponding to water molecules in a strained or distorted tetrahedral coordination such that hydrogen bonding is reduced and some molecular mobility is gained. The HD water is composed of a (III) 3400 $cm^{-1}$ band attributed to water having collapsed hydrogen-bond network with a greater degree of configurational entropy than tetramers and a (IV) 3540 $cm^{-1}$ band for interstitial and undercoordinated water molecules that have broken hydrogen-bonds and high mobility. While any water molecule may belong to many types of these populations over several picoseconds, the model presented here is time-averaged to illustrate major changes to the structure of the water throughout the spatial extent of the nanoporous system. We thus decompose the measured OH vibrational stretching spectra into four Gaussian oscillators as defined by this model to obtain the fraction of LD and HD water in the pores and quantify the progression of the local structure of water in nanopores in a variety of conditions. A fifth oscillator at 3620 $cm^{-1}$ was included in the fits but always converged to a negligible amplitude.

By fitting the absorption spectra of **Figure 1e** to this model (as shown in **Figure S8, Tables S1 and S2)**, we obtain the fraction of LD and HD water in each of the films containing only surface-adsorbed water from the atmosphere. The fraction of LD (HD) water in each film is calculated by integrating the area under each of LD (HD) curves and normalizing by the total area of all LD and HD curves. The fraction of LD water in 3 nm pores was 65.1%, and it increased to 74.3% in 7 nm pores. Decreased structural ordering in films with small pore diameters may be due to crowding effects: the molecular arrangement at the second and third layer of water molecules from the interface may become disrupted by the second and third layers of a neighboring site hosting molecules of a different angular orientation. Thus, nanoconfinement effects become increasingly relevant at the 3nm pore diameter limit.

In **Figure 2** we show how the LD and HD fractions evolve with pore filling factor (PFF), revealing the nature of the hydrogen bond network during evaporation. Specifically, the measurements are performed by first dispensing a 10 µL droplet of DI water onto the np-$TiO_2$, entirely filling the nanopores, and then acquiring an FTIR spectrum every other second, following the evolution of the OH stretching modes as the water evaporates and the PFF decreases until only SW is left and the spectrum ceases to change. The evaporation proceeds through three time windows (**Figures S9** and **S10**): water on top of the film, emptying of the filled pores (starting at PFF = 1), and slow loss of the last surface-water layers. We analyze only the last two. The PFF is calculated by integrating the full absorption of OH band from 2500-3650 $cm^{-1}$ at each point in time. We also introduce $\chi$=LD/HD as the water structural ordering parameter to track changes in water organization in the pores. This allows us to obtain information on the local hydrogen-bonding environment and the density of water as a function of PFF through the evaporation process. By correlating the structural evolution of water within the pores to pore hydration, we provide molecular-level insight to the populations in the np-$TiO_2$ films at different distances from the solid interface.

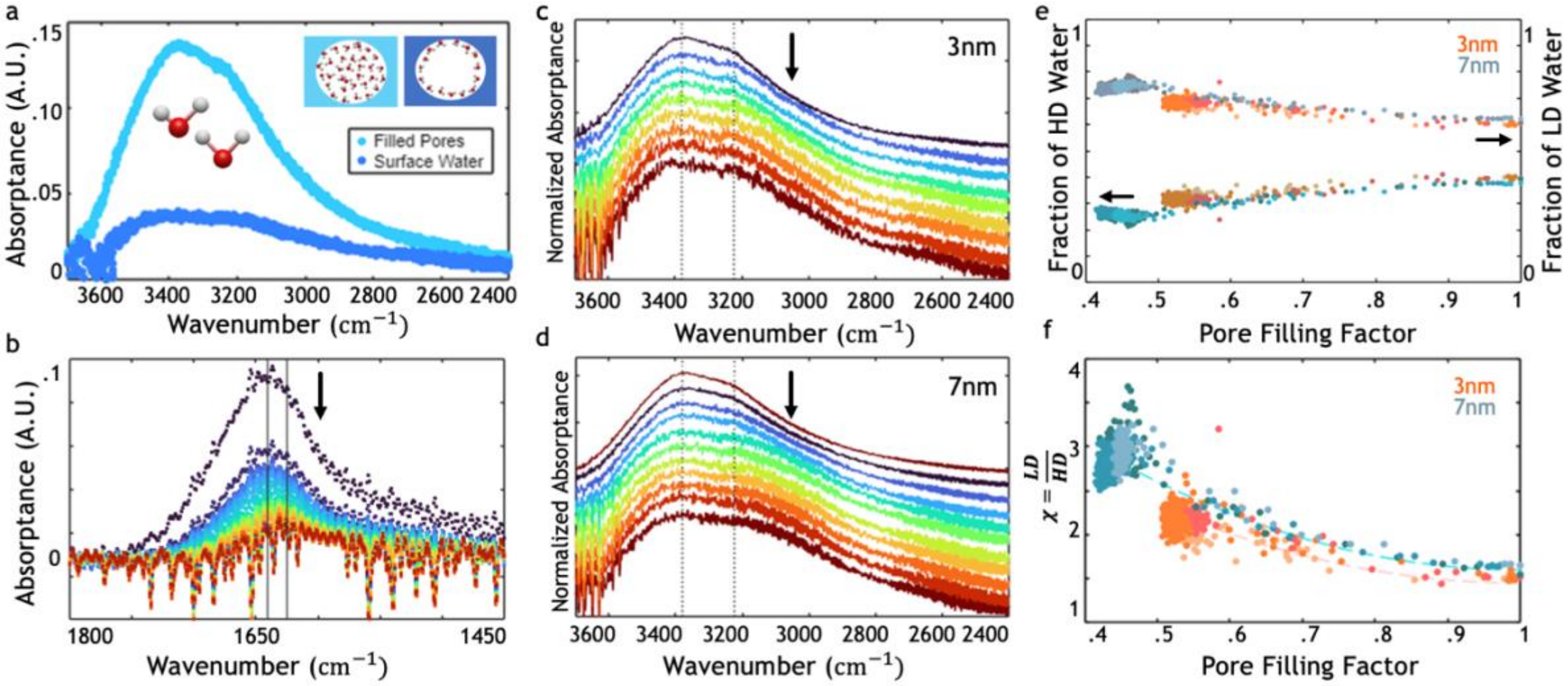

**Figure 2. Evolution of Water Structure with Pore Hydration.** (**a**) FTIR spectrum of the OH stretching vibrations of water when pores are completely filled or only SW remains (schematic as insets). (**b**) Spectral shift of the HOH bend mode as water evaporates out of the pores. Arrow indicates evaporation progress. (**c,d**) Spectral evolution of OH stretching vibrations as water evaporates out of the pores used to classify the structure of water. (**e,f**) Fraction of high- and low-density water, obtained by fitting OH stretching modes to a five-oscillator model representing various species of water clusters as a function of pore filling factor.

By comparing the absorption spectrum of the OH stretching vibration of water completely filling the pores (PFF=1) to the spectrum of emptied pores with only a layer of SW left (**Figure 2a**), the contrast in spectral shape and amplitude of absorption indicate stark structural differences in the organization of the water network in each case. In particular, we see a weaker contribution of the asymmetric vibration ($\nu_3$) in the SW case.

The hydration driven evolution of the OH stretching modes of the water in the pores as a function of time is shown in **Figure 2 c,d** (normalized spectra in **Figure S11**) where both the 3 nm and 7 nm pore films undergo a change in spectral shape characterized by a decreasing contribution of the $\nu_3$ mode. This shows how the OH spectrum of liquid water in the pores evolves from the case of filled pores (blue) to only SW in the pores (red). At PFF = 1, the OH band normalized by film thickness and porosity has the same intensity and lineshape for both pore sizes (**Figure S12**), so differences in water structure between the two films emerge only as the pores empty. These spectra were used to calculate the fraction of LD water and HD water throughout the evaporation process, which are given in **Figure 2e**.

We see, like Baumgartner et al.,[42] that the dominant character of water in the pores transitions from HD to LD as water is emptied from the pores. This indicates that SW tends to be more structured and LD, while bulk pore water tends to be more disordered and HD. The relative contribution of the LD bands is primarily responsible for the changing $\chi$ with PFF and **Figure S13** illustrates an example of the fitting at two extremes of PFF. The increasing LD contribution with decreasing pore hydration indicates that the SW - seen at a low PFF - is more structured and distinct from the type of bulk water in the pores. SW molecules tend to be fully hydrogen bonded with four coordinating bonds. Since the surface and bulk pore water are structurally distinct, we expect the interactions of water and therefore the function of water with ions and molecules to depend on the PFF. In particular, these results are relevant in understanding the humidity dependence in photochemical degradation rates as seen by Li *et al.*[48]

We calculate the water structural ordering parameter, $\chi$, with PFF and fit the $\chi$ curves for films with 3 nm pores and 7 nm pores with quadratic functions of $a \times (PFF - 1)^2 + b$ where $a_{3nm}$=3.5, $a_{7nm}$=4, $b_{3nm}$=1.45, $b_{7nm}$=1.6. The nonlinear increase in $\chi$ as the pores are emptied with evaporation indicates a compounding enrichment of the fraction of LD water or tetrahedrally coordinated water clusters featuring strong hydrogen bonding between water molecules. This suggests that the strongly hydrogen-bonded SW is always retained while the more disordered HD water permeating the pores at high PFF can escape by evaporation. As the distance from the $TiO_2$ interface decreases, we see increased ordering of water molecules in the pores.

These observations are in line with the simulations carried out by Gonzalez Solveyra *et al.*[50] who predicted a nonuniform pore size-dependent pore filling mechanism. In particular, they see a higher degree of uniformity in the increasing water density while filling smaller pores, but filling films with larger pores allows for a state where localized water clusters exist on the surface before condensation. The reverse applied to our results could explain the mechanism responsible for the observation of quadratically decreasing water density upon desorption: instead of water molecules leaving from the inside out with radial symmetry causing monotonously increasing water ordering during evaporation, localized water clusters with a lower degree of water structuring may distort the radial symmetry and cause differences in the water structure around one pore. Therefore, we suppose this provides evidence for an adsorption/desorption mechanism where radial symmetry in pore hydration is broken as suggested by Gonzalez Solveyra *et al.*

Additional evidence to the evolving hydrogen-bond network of water is seen by monitoring the shift of the bending mode of water, $\nu_2$, as water evaporates out of the pores. The peak of the $\nu_2$ mode of molecular water shown in **Figure 2b** redshifts from its nominal value of 1640 $\text{cm}^{-1}$ in bulk water to 1612 $\text{cm}^{-1}$ as the PFF decreases, or as the pores are emptied of water (**Figure S14**). At the lowest PFF, the far-field FTIR transmission is exclusively sensitive to SW while with higher PFFs this spectroscopic method sums all surface and bulk pore water contributions. This measurement is consistent with the DFT calculations carried out on nanoconfined water in titania nanoclusters by Kevorkyants *et al.*[64] We find agreement in that the frequency of the bending mode depends on the distance from the interface, and the titania interface causes a $\nu_2$ vibrational feature at 1560 $\text{cm}^{-1}$ that becomes increasingly resolved as the bulk water evaporates away. Thus, with decreasing pore hydration the bending mode of water resolves a transition from “bulk”-like water to interfacially ordered water.

We see that selecting the operational titania pore size and humidity can result in varying degrees of water molecule structural ordering. Pore size determines the fraction of water in titania pores with high mobility and environmental humidity determines the degree of pore filling which in turn dictates the degree of hydrogen-bond in the water clusters present. Water’s role in any given photocatalytic or molecular transport process is dependent on its structure. Therefore, our characterization of water structures is crucial to choosing optimal conditions to steer energy technologies using nanoporous systems toward desired outcomes and processes. For example, Lin *et al.* have shown that flexible hydrogen-bond networks promote photocatalytic $H_2$ evolution more efficiently in $TiO_2$ nanoparticles.[27]

Since nanoconfinement is thought to induce correlations between neighboring water molecules' dipole moments[77] causing the well-studied improvements in proton transfer rates and separately, particle diffusion is reduced in highly structured water, we expect these findings to have important implications in surface mediated photochemistry. The structural picture we show also gives a molecular-level view of the loss of photocatalytic degradation activity of porous $TiO_2$ at high humidity, where excess water competes for surface sites and slows the transport of reactants.[48,78] The interaction between surface adsorbed water and pollutant molecules will heavily depend on the water structure which we have characterized above.

## 3. Structural Evolution of Water Hydrogen-Bond Network During Photocatalytic Degradation Reaction

To gain insight into the behavior of SW in interfacial photochemistry, we probe the evolution of the structure of adsorbed SW - by spectroscopically monitoring subtle changes in the OH vibrational modes of the SW - as a photochemical degradation reaction was driven. Specifically, we investigate the cyanobenzoic acid (CB) degradation reaction induced by the photoexcitation of carriers in the np-$TiO_2$ by a 365 nm UV lamp (setup in **Figure S15**). In fact, the acquired FTIR spectra simultaneously monitor the progress of the CB degradation reaction via the magnitude of the carbonyl (C=O) stretching vibration at 1700 $\text{cm}^{-1}$ related to the surface adsorbed CB. The photodegradation reaction occurred in a low PFF regime as the CB molecule was first let adsorb onto the np-$TiO_2$ surface before the UV lamp was turned on.

**Figure 3 a** and **b** show the concurrent evolution of the OH stretching vibration of the SW (left) and the carbonyl stretching vibration (right). Since the CB has weak absorption at the frequency of the water OH stretching vibrations, the contribution of the CB absorption in the OH spectral band was subtracted out in the given spectra with an appropriate factor capturing the amount of CB left (CB reference spectrum on $CaF_2$ in **Figure S16**). Blue and yellow colored lines give the spectra for early and late times in the reaction respectively. As the CB degradation progresses, indicated by weakening absorption of the carbonyl stretch vibration over time, we see the amount of SW growing alongside changes to the spectral shape of the OH vibrations. Part of this additional water may be coming from the environment or produced by the reaction itself, as complete oxidation of CB yields about two $H_2O$ molecules per molecule, together with $CO_2$ and nitrogen-containing products. Strongly adsorbed hydroxylated intermediates could likewise occupy sites otherwise available to water. The spectral shape distortions are primarily an increase of absorptance around 3100 $\text{cm}^{-1}$ in both the 3 nm and 7 nm pore films as well as a decrease in the 3400 $\text{cm}^{-1}$ shoulder for the 7 nm pore sized film. As spectra are acquired over a total time of 2 hours, we see the reaction progresses more quickly for the film with 3nm pores than that with 7nm pores (larger decrease in carbonyl signal over time) due to the greater active surface area available.

We again characterized the structural evolution of the SW by decomposing the acquired OH spectra into the previously discussed water populations corresponding to the LD/HD model. We show the calculated fractions of LD and HD water as the CB degrades in **Figure 3c** and the calculated $\chi$ structural ordering parameter in **Figure 3d**. We see by the nonzero slope of these curves that the water structure evolves with the progression of the reaction. The linear fit of the structural ordering data was $0.85 - x \cdot 4.5$ for 3 nm pore films and $0.9 - x \cdot 7$ for 7 nm pore films where $x$ is CB absorbance. The increasing $\chi$ parameter as the CB degrades explicitly demonstrates the tendency of structured SW to occupy surface sites as CB is removed from the film as the CB is degraded at the $TiO_2$ interface.

A control without CB shows that illumination alone does not cause this increase: after evaporation, $\chi$ of the surface water is 1.6 under UV and 1.9 in the dark (**Figure S17)**, consistent with the photoinduced hydrophilicity of $TiO_2$ or water desorption by heating from the lamp. Additionally, the discrepancy in the fitted slope for the curves in **Figure 3d** points to a pore-size dependent restructuring efficiency in the SW. In particular, the larger slope in the 7 nm pore films captures the decreasing $3400\ \mathrm{cm}^{-1}$ shoulder with reaction progress that was not seen in the 3 nm pore films. It seems to indicate that for the same amount of degraded CB molecule, larger pores force the SW to restructure more, so we speculate that this effect is related to the available surface area on each pore. An equal number of CB molecules will cover more of the surface of 7 nm pore films than 3 nm pore films, so a larger relative change to the SW structural coordination must occur upon the degradation of those CB molecules.

**Figure 3d** directly shows the evolution of the hydrogen-bond network in *operando* during the photocatalytic reaction, giving molecular level insight into how redistribution of water populations tends toward a highly structured tetrahedrally coordinated water environment as the reaction progresses. Our results evidence that (1) the surface hydration - shown by the growing OH vibrational mode over reaction progress (**Figure 3 a,b**) - is influenced by the photocatalytic reaction progress; and (2) the structure of the SW mediating the reaction evolves at a rate dependent on the pore size **(Figure 3 d).** This first result is consistent with Li *et al.*[48] who have shown that the adsorbed pollutant molecules are replaced by SW over the reaction progress, and our second observation about the structural evolution of water adds key insights to the way SW is able to interact with the degrading pollutant molecules. Our observation that the structure of water interacting with the titania interface and degrading molecule changes depending on the amount of remaining unreacted molecule helps us understand what types of water structures are involved in photocatalytic surface chemistry. Identification of the types of water structures involved is ultimately useful in mapping the possible charge transport routes involved in interfacial photochemistry.

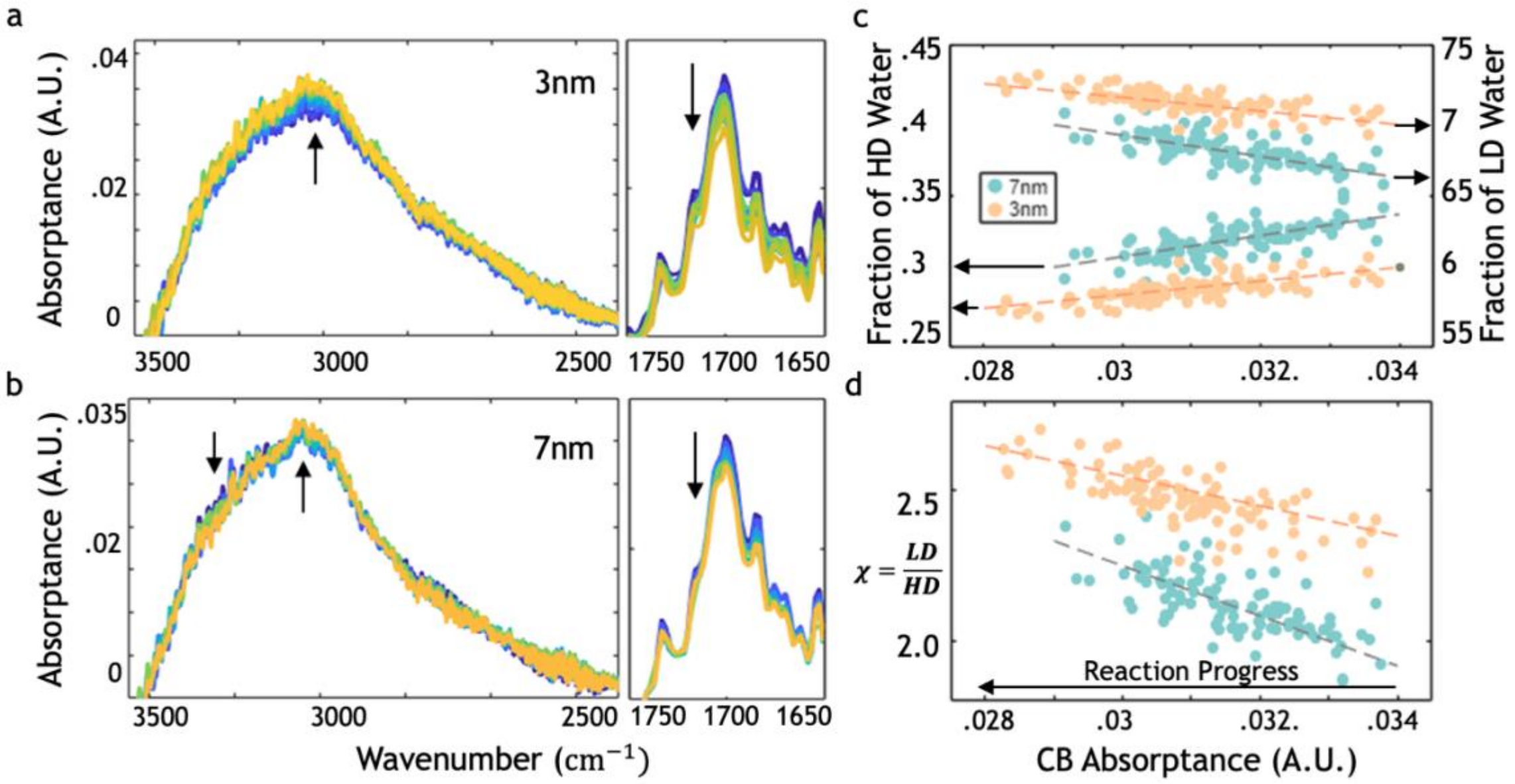

**Figure 3. Evolution of Water Structure Through Cyanobenzoic Acid (CB) Photocatalytic Degradation Reaction.** (**a**,**b**) Absorption by OH stretching vibration of SW (left) and CB molecule (right) used to calculate (**c**,**d**) the fraction of low- and high-density water and $\chi$ value at each point of the CB degradation reaction by fitting to the five-oscillator model. Blue and yellow curves show absorption at the beginning and end of the reaction respectively. The data were collected over the same time duration: 100 scans with 10 scans per spectrum collected every 30s.

## 4. Structural Perturbations to Aqueous Interfacial Environments

Lastly, we consider how the SW is affected by perturbations to its local environment. By investigating the SW spectra in varying pH environments, we find surface pH determines the degree of hydration and structure of SW on the porous $TiO_2$. The surface pH is known to modify interfacial populations of $Ti–OH_2^+$, Ti–OH, and $Ti–O^-$ groups and changes in water orientation have been used to report on the ratio of protonated and deprotonated species with nonlinear spectroscopies.[79] Our methodology is also sensitive to interfacial water structuring due to interfacial ionic adsorption perturbing the titania surface charge.[80,81] By allowing various solutions of ions dissolved in de-ionized water to adsorb onto the porous titania interfaces and probing the IR vibrational modes, we gain insight to how confinement, ionic adsorption, and ionic hydrodynamic radii affect the restructuring of water molecules at the interface.

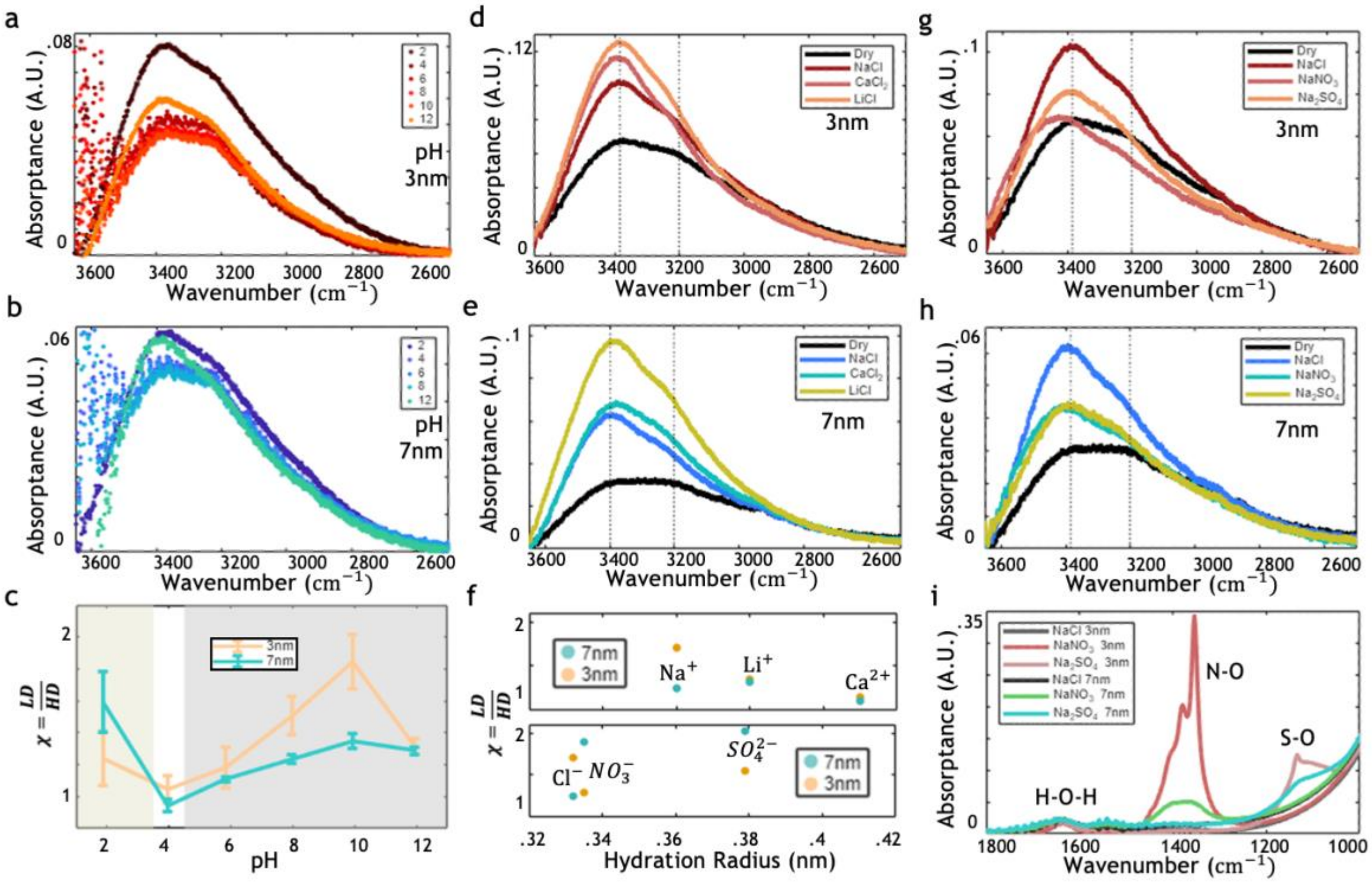

**Figure 4. Perturbation of Water Structure with Surface Ionic Species and pH.** FTIR spectra depict OH stretching vibrations of SW when in the presence of (**a,b**) SW with pH 2-12 (**d,e**) $Na^+$, $Ca^{2+}$, or $Li^+$ cations (**g,h**) $Cl^-$, $NO_3^-$, or $SO_4^{2-}$ anions. (**c,f**) $\chi$ calculated for various surface ionic species and pH values. Green (gray) shaded regions of (**c**) indicate pH associated with positive (negative) surface charge, and the unshaded region corresponds to the PZC. (**i**) Symmetric N-O

and S-O vibrations of surface adsorbed nitrate and sulfate species on 3nm and 7nm pore size films provide surface affinity information.

### 4a. pH

The spectra of **Figure 4 a** and **b** show relative differences in the amount of surface adsorbed water as a function of pH, both in the maximum absorption as well as for the contribution of LD and HD water structures. With these spectra, we find the pH dependent structural ordering parameter of **Figure 4c**.

The surface pH therefore affects surface charge which in turn affects surface hydration and the degree of water structural ordering. With increasing surface charge, interfacial electrostatic fields reaching into the pore stimulate orientational ordering of the SW and require more layers of SW to screen the electrostatic fields. On the other hand, at the point of zero surface charge - also known as point of zero charge (PZC) - water will be minimally oriented and there will be minimal surface hydration because less SW would be needed to screen the surface electrostatic fields. We identify the minima of $\chi$ at $3.96 \pm 0.01$ in **Figure 4c** as an approximation of the PZC because measurements were done with large pH intervals. At the PZC the surface is electrically neutral, so water structure is maximally disordered. Therefore, pH values below (above) the minima of $\chi$ are respectively indicative of positive (negative) $TiO_2$ surface charge and shown in green (gray) shaded regions. Moreover, higher surface charge causes a greater quantity of surface adsorbed water to be detected at the interface independent of the surface polarity as seen in **Figure 4 a** and **b**. Additionally, confinement seems to play a role in improving the visibility of the PZC minimum, or depth of the dip in $\chi$, of **Figure 4c**.

We emphasize that the LD/HD modal decomposition model is particularly well suited to describe the zeta potential and identify PZC in porous systems like ours as water structure is highly sensitive to surface charging. Other studies have shown that FTIR spectroscopy can be used to identify the PZC[82,83], but have not made use of the water structure to estimate it. Nonlinear spectroscopies have also established that PZC can also be identified in systems involving SW, and our estimation agrees with a reported value of 4.8 for $\alpha$-$TiO_2$.[84] Photocatalytic efficiencies in nanoporous systems depend on the surface charge and molecular transport within nanoporous channels, so identifying the PZC is a crucial material characterization step. This methodology for identifying the PZC is simple and can translate across materials platforms.

### 4b. Ions

Now we comment on the varying levels of hydration and structural ordering - given by OH absorbance maxima and OH stretching spectral shape - when various ionic species are adsorbed onto the titania surface.

When adsorbing $Li^+$, $Ca^{2+}$, and $Na^+$ chloride salts onto the surface we see varying levels of hydration in addition to the perturbations of the OH stretching vibration spectral shape as shown in **Figure 4 d** and **e**. For films of both 3 nm and 7 nm pores we see that the $Li^+$ ion causes the greatest OH vibrational signal to be detected followed by $Ca^{2+}$ then $Na^+$. This may reflect that more SW molecules are present in the pores when $Li^+$ is distributed within the porous titania. We attribute this effect to its surface affinity and large hydrodynamic radius.[85,86] The $Li^+$ ion is small, and its decaying electrostatic fields restructure water molecules to form a relatively large hydration shell composed of many layers. Although $Ca^{2+}$ has a larger hydration radius than $Li^+$, the films hold less water with $Ca^{2+}$. This may reflect its strong affinity for titania: $Ca^{2+}$ can adsorb directly on the surface, forming strong directional bonds,[87,88] which would partly strip its hydration shell and displace surface water. The hygroscopicity of the salts themselves may also contribute. LiCl has a deliquescence RH of about 11% at 25 °C,[89] so at the 30% RH of our measurements it forms a concentrated aqueous solution even outside the pores, whereas NaCl (deliquescence RH ≈ 75%) remains crystalline and $CaCl_2$ lies close to its deliquescence point. Part of the additional OH signal measured with LiCl may therefore originate from water absorbed by the salt itself, in addition to water organized at the ion–titania interface.

By analyzing the spectral shape of the OH stretching vibrations with our modal decomposition methodology, **Figure 4f** shows that $\chi$ increases in the order $Ca^{2+}<Li^+<Na^+$ for both pore sizes. Because the ions differ in charge and ion-surface interactions, the hydration radius does not exclusively describe this trend. The low degree of structural ordering of the $Ca^{2+}$ ion could reflect combined effects of its divalent charge, compressed hydration-shell interactions, and $TiO_2$ surface affinity. Differences in $\chi$ for the 3 nm and 7 nm pore films suggest ion-specific confinement modulation of the water network structuring. These results establish a correlation between ion identity and inferred hydrogen-bond environments of interfacial water within the nanoporous $TiO_2$.

The identity of different anions adsorbed on the surface similarly affects the quantity and structural ordering of interfacial water through distinct ionic adsorption affinities, hydrodynamic radii, and confinement disruptions. With **Figure 4i** it seems that nitrates and sulfates are not adsorbed onto the titania surface with equal preference, and the adsorption quantity also depends on the pore size. The nitrate and sulfate stretching vibrations at 1410 and 1120 $\mathrm{cm}^{-1}$ respectively indicate how much of each ion was adsorbed onto the surface. In particular, we see enhanced adsorption for both anions when the pore size decreases as more surface area provides increased adsorption sites. (Note the low energy absorptance offset of Figure 4i is caused by light absorption of the $CaF_2$ substrate.)

We highlight the blueshift of the OH stretch vibrations in the presence of nitrate groups, providing evidence for the shortening of the intramolecular OH covalent bond and weakening of the local hydrogen bond networks in this environment. Nitrate and chloride anions have similar hydration radius, and we observe very similar water structuring in the two cases (**Figure 4f**). Though we see water structuring does not simply depend on hydration radius. Because hydration radius does not distinguish $Cl^-$ and nitrate structural ordering and $Cl^-$ has more adsorbed water than sulfate and nitrate, the hydration radius is not the primary driver of what we observe as the maximally hydrated surface. Surface hydration and structural ordering are therefore caused by several competing effects including net surface charge, ionic affinity, and hydration radius. In particular, the pore-size dependent response of ions suggests that the local environment of the ion influences the distribution of surrounding water networks. Together, these observations indicate that ion identity and confinement jointly determine the spectroscopic response of confined interfacial water.

We show the hydrodynamic radius does not exclusively dictate the degree of ionic hydration at the titania interface as preferential ionic adsorption and net surface charge play key roles. We observe that hydrodynamic radii sequencing, surface affinity, and net surface charge all affect the degree of structural ordering of water molecules and ionic hydration. Ion transport rates in supercapacitor and ion battery devices are affected by the structural ordering of water so understanding ion-specific water structure states is necessary in selecting optimal operational ions and nanoporous materials.

# Conclusion

We characterized how pore hydration, photocatalytic reaction progress, ionic adsorption, and surface charging all contribute to perturbing the structure of water networks within nanoporous titania. The dynamically evolving OH stretching vibrations of water molecules measured with far-field FTIR spectroscopy through all these processes, along with decomposition into low- and high-density water populations allows us to gain molecular level insight to the intermolecular structuring environments of the water networks present inside nanoporous semiconducting films for the first time. Tracking our structural ordering parameter $\chi$ throughout film drying and photocatalytic reaction progress enabled the evolution of the hydrogen-bond network to be monitored in *operando*, giving molecular level insight into how confinement and surface interaction influence water organization during each process and in conditions of varying surface ions and pH. While there is still a need to determine how the water structure affects its function in various processes, our study provides structural information of water in a nanoporous semiconductor throughout evaporation and photocatalytic processes and in various surface charge conditions which is helpful in determining the best operational parameters like pore diameter, ambient humidity, surface pH, and ion species. We anticipate these findings to inform progress in the quest of improving photocatalytic reactions, supercapacitors, ion batteries and other energy generation and storage device efficiencies where porous titania is a cornerstone energy material.

# Methods

## Film Preparation.

Mesoporous titania thin films were fabricated by spin-coating (4000 rpm) a solution containing $Ti(iPrO)_4$, acetylacetone (acac), HCl, ethanol, water and pluronic F127 in a molar ratio 1:1:4:40:14:0.005 onto the $CaF_2$ substrates. Immediately after deposition, each film was exposed to water vapour for 30 seconds. Films were annealed at 350 ºC for 2 hours (ramp 1 ºC/min). At this annealing temperature, EISA titania films are expected to be amorphous or weakly crystalline.[90] The solution used for the 3nm pores was Ti(iPrO)4, acac, HCl, ethanol, water and Brij58 in a molar ratio 1:1:4:40:14:0.05. Pluronic® F127 ((PEO)106(PPO)70(PEO)106 where PEO = poly(ethylene oxide) and PPO = poly(propylene oxide)) and Brij® 58 (Polyoxyethylene

(20) cetyl ether) were purchased from Sigma-Aldrich. The oxygen plasma pretreatment for surface activation performed before all measurements used a flow of 400 ml/min and a power of 1000W for 1 minute. Scanning electron microscopy with a Zeiss Merlin (CIME, EPFL, 3kV beam, InLens detector, 100pA current) characterized nanoporous films as did BET measurements at 77K with $N_2$ gas and 10s equilibration interval on .091g of np- $TiO_2$ on the films with 7nm pore diameter.

## Spectroscopic Measurements.

FTIR transmission measurements were done in Bruker 70v microscope accessory with 4 $cm^{-1}$ resolution, MIR source, KBr beamsplitter, MCT detector, interferometer scan speed 20kHz, and a lens permitting a large NA. Evaporation measurements took 1 interferometer scan every other second to acquire spectra and CB degradation measurements took 10 scans per spectrum every 30s. Steady state spectra (Figure 1e,2a, 4-a,b,d,e,g,h,i) took 20 scans per spectra. The SHG measurement used 53mW of a 1030nm laser with acquisition time 60s. A line scan took 10 measurements 10um apart and we show averaged data. Ellipsometry at incidence angles of 55 °, 65 °, and 75 ° and 2 second acquisition time with a Woollam RC2 Ellipsometer. UV-vis absorption data was acquired with a commercial Shimadzu UV-2600 UV-vis-NIR spectrophotometer with an integrating sphere (ISR-2600 PLUS Shimadzu) setup. All spectroscopic measurements were done in an enclosed chamber with plastic walls absorbing UV light from the room at 30% room humidity and 22ºC.

## CB Degradation.

A 50 microliter drop of 25 mM solution of CB in ethanol was dropcasted on the film and dried before and all spectra were acquired in a single spot as a 365 nm lamp (Thorlabs M365L3 driven at maximum power with nominal output power of 1290mW and irradiance 14.4 $\mu W/mm^2$) illuminated the sample 2 inches away. Details on the experimental setup are shown in Figure S17. The same FTIR spectra were used to monitor the progress of CB degradation through the C=O stretching band of the carboxylic acid group at 1700 $cm^{-1}$. This band arises from protonated COOH groups, i.e., CB that is not deprotonated at the $TiO_2$ surface; CB bound to $TiO_2$ as a carboxylate would instead absorb at approximately 1400–1550 $cm^{-1}$. Since benzoic acids adsorb only weakly on $TiO_2$,[91] we use the 1700 $cm^{-1}$ band as a measure of the total amount of CB remaining on the film. The asymmetric carboxylate band overlaps with the tail of the water bending mode (~1612 $cm^{-1}$) and could not be analyzed reliably.

Ionic Solutions.

Ionic solutions of 20 microliters prepared at a 10 mM concentration in water were dropcasted onto the films and let dry before being measured. The solutions used were LiCl (Sigma-Aldrich, BioUltra, ≥99.0%), NaCl (Sigma-Aldrich, puriss p.a. 99.5%), $CaCl_2$ (Sigma-Aldrich, BioReagent, ≥96.0%), $NaNO_3$ (Thermo Scientific Chemicals, 99+%) or $Na_2SO_4$ (Sigma-Aldrich, ACS reagent, ≥99.0%). Solutions with different pH values were prepared by adjusting the pH of 10 mM aqueous NaCl solutions through the dropwise addition of NaOH or HCl solutions. The final pH was measured using a calibrated pH meter (Metrohm) and the error on the pH reading is 0.01.

Oscillator Decomposition.

To obtain the curves of Figure 2 e and f, the normalized spectra at every PFF were fit to the oscillator model with oscillators at 3140, 3220, 3400, 3540 and 3620 $\text{cm}^{-1}$ (fits to zero). In fitting curves corresponding to the OH stretching vibrations of water, the energies had a flexibility of ± 10 $\text{cm}^{-1}$, and the amplitude and linewidth of each oscillator were the primary variable parameters. The area under LD and HD peaks was integrated over wavenumber, and the fraction of LD or HD water was calculated by LD Fraction=LD/(LD+HD) and HD Fraction=1-LD Fraction.

## Acknowledgements

The authors thank F. Brikh, I. Sinev, N. Glebov, and B. Dagli for setup assistance with FTIR measurements. We thank I. Ahmed for helping with BET measurements and Karen Scrivener for providing access to the laboratory facilities. We thank R. Valenza for his help with UV-vis measurements and Sophia Haussener for providing access to the laboratory facilities. G.D., P.V., D.D. and G.T. acknowledge financial support from SNSF Starting Grant 211695. The authors also acknowledge the support of the following experimental facilities at EPFL: Centre for MicroNanofabrication (CMi) and Interdisciplinary Centre for Electron Microscopy (CIME).

## Contributions

G.T. supervised the project and acquired funding. G.D., P.V., and G.T. conceived the experiments. P.V. and G.D. fabricated and characterized the samples. G.D. performed the FTIR measurements and, together with D.D., the SHG measurements. G.D., P.V., and G.T. analyzed the data and wrote the manuscript. All authors contributed to the discussions and have given approval to the final version of the manuscript.